\documentclass[
preprint,
showpacs,
nofootinbib,
amsmath,amssymb,
aps,prd
]{revtex4-1}

\usepackage{natbib}
\usepackage{xcolor}
\usepackage{graphicx}
\graphicspath{{figures/}{figures/nonsegmented/}}
\usepackage{dcolumn}
\usepackage{bm}
\usepackage{appendix}

\DeclareRobustCommand{\edit}[1]{{\color{black}#1}}

\begin{document}

\title{A New Detection Statistic for EMRI searches}

\author{Curt Cutler}
\affiliation{Jet Propulsion Laboratory, California Institute of Technology, Pasadena, CA 91109, U.S.A.}

\author{Mar\'ia Jos\'{e} Bustamante-Rosell }
\affiliation{NASA Marshall Space Flight Center, Huntsville, AL 35812, USA}

\date{}

\begin{abstract}

The LISA gravitational-wave mission, currently planned to launch in 2035, should detect several types of sources, including white-dwarf binaries in our galaxy, massive black hole mergers throughout the observable universe, and the inspirals of stellar-mass compact objects into massive black holes in galactic nuclei.  The last are referred to as ``extreme-mass-ratio inspirals'', or EMRIs, and should be observable out to redshift $z \sim 1$. Developing a sensitive search algorithm for EMRIs is currently the ``tallest pole'' for the data analysts designing and building the entire LISA data analysis pipeline.  Two of the challenges for EMRIs are that i) the expected signals will be weak (and so must be dug out of the noise with something akin to matched filtering), and ii) the signals are long lasting and the parameter space to be searched is correspondingly vast.

An EMRI signal is a sum of harmonics, each of which appears as a chirp in the data.  For a large fraction of EMRIs, we expect that one or a few chirping harmonics will dominate the signal-to-noise.
Here we introduce a novel detection statistic for chirp signals
and show that it is far more sensitive than ``optimal matched filtering'' at points in parameter space where the overlap between waveform template and embedded signal is only modest.
We motivate the statistic (which we denote $H$), define it, describe an efficient way to calculate it, estimate its sensitivity, and demonstrate it numerically on a simplified version of EMRI signals. For these simplified test cases, we compare the sensitivity of two versions of the search: one using the standard matched-filter statistic and the other using our $H$. In our simple experiments, the $H$-version can localize sources \edit{at distances approximately 1.5 and 1.67 times those reached by} the matched-filter
\edit{search at matched observed localization fractions, in the catalog box and in a box ten times wider in each of the five parameters, respectively.}

While our principal application is EMRI searches, the basic method is quite general; i.e., we believe it could be useful for other types of searches.
\end{abstract}

\maketitle

\section{Introduction}\label{sec:intro}

Developing a sensitive search pipeline for extreme-mass-ratio inspiral (EMRI) signals is generally considered the current ``tallest pole'' in developing a full data analysis pipeline for the joint ESA/NASA Laser Interferometer Space Antenna (LISA), planned to launch in 2035.  The most straightforward search, in which a grid is placed on parameter space and optimal matched filtering is performed at each gridpoint, was somewhat crudely estimated to require $\sim 10^{40}$ grid points~\cite{gair2004event}, which is completely impractical computationally. Currently the most sensitive EMRI search seems to be the one developed by Speri et al.~\cite{speri2026single},  who combine i) phenomenological templates, ii) a semi-coherent search statistic, and iii) well-known optimizers in demonstrating  the ability to detect $\sim 94\%$ (at false alarm probability = 0.01) of their injections that have (single-harmonic) $\mathrm{SNR} = 30$.
While this is an impressive improvement over all previous EMRI search algorithms, this is
significantly less sensitive than
the community of LISA scientists hopes to achieve.

Here we introduce a new detection statistic for EMRI signals embedded in LISA data. We will show that our new statistic is much more sensitive than the standard matched filter statistic when evaluated at a point in parameter space that is not very close to the parameters of an embedded signal (where the meaning of ``not very close'' is postponed to later in this paper).

The first two subsections of Sec.~\ref{sec:motivations} present our conventions and then motivate and define our new detection statistic $H$.   In a real EMRI search, $H$ will need to be calculated many times as ``walkers'' move around in parameter space, so we want to calculate it efficiently. Our method for calculating $H$ efficiently is described in Sec.~\ref{sec:efficient}.
Sec.~\ref{sec:back} presents back-of-the-envelope estimates for \edit{the fixed-window response of $H$} and compares it with similar estimates of \edit{the single-delay response of the matched-filter statistic $P$}.
In this paper, we use a simplified EMRI model so that we can explore the behavior of the search with short runs on our laptops.  That model is described in Sec.~\ref{sec:model}.
Sec.~\ref{sec:search} describes the basic search method
(we use a popular optimizer to find the maximum of our search statistic on a reduced parameter space), and  Sec.~\ref{sec:results} presents exploratory results for our simplified searches, including comparison to searches that seek to maximize the standard matched-filter statistic.

We regard our results as a ``proof of concept'' for our ideas, as opposed to the strongest possible results.
Sec.~\ref{sec:summary} summarizes our method and results, and it discusses what remains to be done to turn our results into a full EMRI search, with emphasis on next steps.

The appendices address somewhat technical issues that arise in the bulk of the paper.
Appendix~\ref{Cheby} describes in greater detail many aspects of the implementation presented in Secs.~\ref{sec:model} and~\ref{sec:search}.
Our definition of $H$ includes a factor $Q_{\rm id}^{1/2}$, so that each window score $H_{i,N}$ \edit{has approximately unit variance} for noise-only data.  Appendix~\ref{Qfac} shows how to calculate the factor $Q_{\rm id}$ in general, calculates it analytically for one simple case, and gives numerical results for two other cases.
Appendix~\ref{analytic} calculates  the sensitivity of $H$ for one analytically tractable case, both to validate the back-of-the-envelope estimate in Sec.~\ref{sec:back}, and to walk the reader through one example calculation.
Appendix~\ref{sec:fullsearch} presents some initial estimates and thoughts regarding two of the items of future work listed in Sec.~\ref{sec:summary}: i) accounting for the modulations induced by LISA's motion, and ii) extending the search to the case of many overlapping EMRI sources.

Next we list some things that the reader will {\it not} find in this paper.  First, all of our estimates assume stationary, Gaussian noise, and the modifications to the statistic that will be necessary when applying it to non-stationary noise with glitches and gaps is postponed to later work.
The history of the development of data analysis algorithms in GW astronomy is that one takes a detection statistic appropriate for stationary, Gaussian noise, and then modifies it (e.g., by adding vetoes) to account for deviations from stationarity and Gaussianity.  We expect that our new statistic will require similar modifications, but do not attempt such here.

Second, in this paper we are primarily concerned with the search problem, i.e. with source detection and a fairly accurate determination of the source parameters.  The idea is to use an optimizer (in this paper, the differential evolution optimizer, scipy.\allowbreak optimize.\allowbreak differential\_evolution), to identify fairly small regions of parameter space that surround the true parameters of an embedded EMRI signal, but our expectation is that some other algorithm (e.g., some form of MCMC) will then be used to map the posterior probability distribution on parameter space as accurately as possible.

\section{Our new statistic: motivations, definition, and an efficient implementation}\label{sec:motivations}
Our motivations can be summarized in a couple figures and a small amount of  related algebra. The algebra requires that we state our conventions, so we start with those.

\subsection{Conventions}
Our conventions are the following. The spectral density of the noise, $S_n(f)$, defines a natural (complex, hermitian) inner product on the space of possible signals:

\begin{equation}\label{eq:inner-product}
 \langle s_1|s_2\rangle \equiv 4 \int_{0}^{\infty}\frac{\tilde s_1^*(f) \ \tilde s_2(f)} {S_n(f)} df
\end{equation}
where $S_n(f)$ is the single-sided noise spectral density and our Fourier-transform convention is
\begin{equation}
 \tilde s(f) = \int_{-\infty}^{\infty}\,s(t)  e^{2\pi i f t} dt   \, .
\end{equation}

Then given data $d(t)$ and some normalized template $h(t)$, we define a complex matched filter statistic $\rho \equiv \langle d|h\rangle$, with the SNR of the template being = ${\rm Re}\{\rho\}$.  The phase-maximized version of $\rho$ is then just $|\rho|$, \edit{which in noise alone at a fixed template and delay follows} a Rayleigh distribution with mean value $\sqrt{\pi/2}$ and standard deviation $\sqrt{2 - \pi/2}$.

Finally, define $h_{\tau}(t) \equiv   h(t+\tau)$, implying $\tilde h_{\tau}(f) = e^{-2 \pi i f \tau} \tilde h(f)$, so

\begin{equation}\label{eq:delay-correlation}
\rho_{\tau} \ = 4 \int_{0}^{\infty}\frac{\tilde d^*(f)  \tilde h(f) e^{-2 \pi i f \tau}}  {S_n(f)} df
\end{equation}
which is just the inverse Fourier transform of $\frac{4\tilde d^*(f)  \tilde h(f)}{S_n(f)}$, and so can be calculated for all discrete $\tau$  using the (inverse) FFT.

\subsection{Motivations and Definition}

\begin{figure*}[t]
\centering
\includegraphics[width=\textwidth]{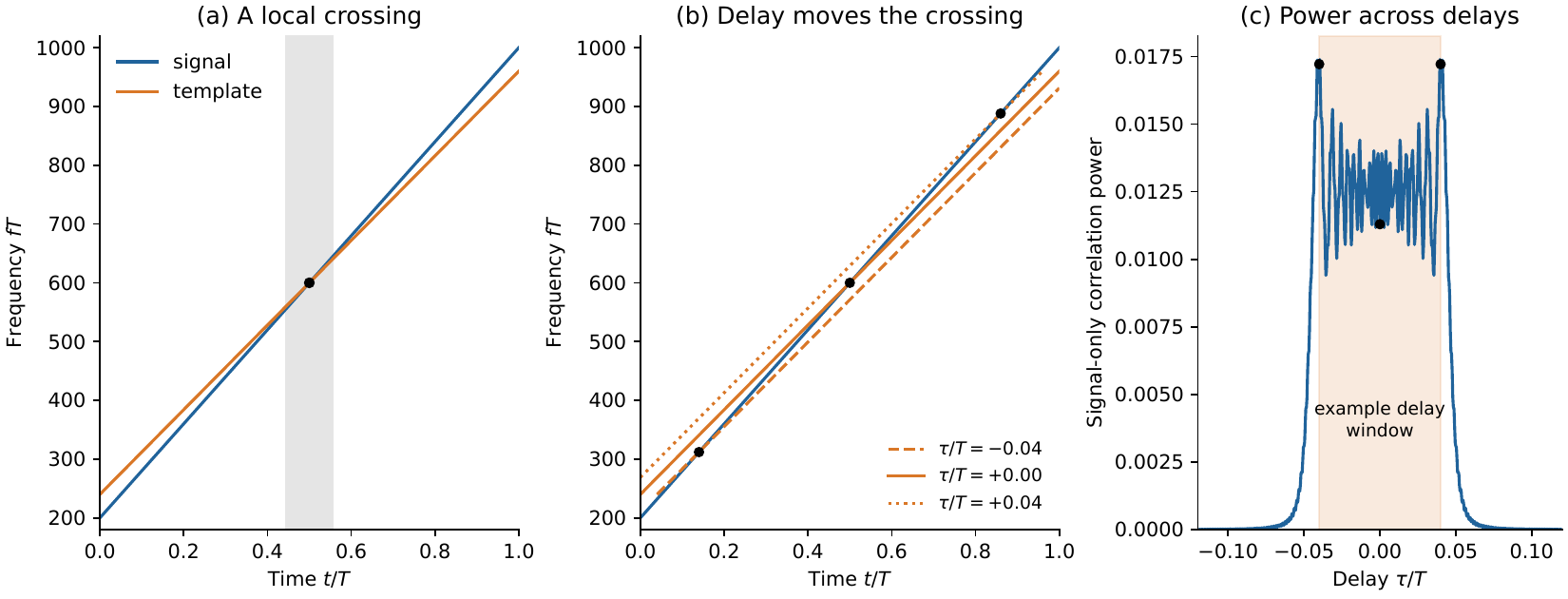}
\caption{Illustration with two unit-norm linear chirps, supported on $0\le t/T\le1$.
(a) Their frequency tracks cross, producing a local coherent contribution; the shaded interval has width $t_{\rm coh}/T$.
(b) Shifting the template moves the crossing along the signal.
(c) Direct integration of the signal-only overlap shows power over a range of delays; the shaded interval illustrates a possible window.
The tracks are $f_0T=200+800t/T$ and $f_1T=240+720t/T$.}
\label{fig:delay-motivation}
\end{figure*}

Much of this paper is motivated by observations illustrated in Fig.~\ref{fig:delay-motivation}.
Consider two long ($\gg 10^4$ cycles) chirp waveforms $h_0$ and $h_1$.  For simplicity assume they are both normalized, and consider the case where they have small but non-negligible overlap, e.g., $\langle h_0|h_1\rangle =  \epsilon$
where $\epsilon$ is roughly in the range $[10^{-3} , 0.3]$.   (In the Introduction we referred to templates that have ``modest'' overlap with an actual embedded signal.  This is what we meant by ``modest''.)  The fact that they have non-negligible overlap means that their tracks in the $f-t$ plane overlap at least at one point, as illustrated in Fig.~\ref{fig:delay-motivation}a.
  The point is that SNR accumulates near the point where the two curves cross, since near that point the two waveforms are ``beating together''.   Let the two curves be $f_0(t)$ and $f_1(t)$, and define $\Delta \dot f = \dot f_0 -\dot f_1 $
to be the difference in frequency derivatives at the crossing point, then one can show using the stationary phase approximation that the phase-maximized overlap between the two signals is the same as if they were perfectly in-synch for a duration $t_{\rm coh} = |\Delta \dot f|^{-1/2}$ \cite{cutler2006big} (evaluated at the moment of overlap), or
\begin{equation}\label{eq:tcoh}
 t_{\rm coh} = 7.95 \times 10^{5}\,{\rm s}   \biggl(\frac{\lambda}{10^{-2}}\biggr)^{-1/2}   \biggl(\frac{\dot f}{5\,{\rm mHz}/1\,{\rm yr}}\, \biggr)^{-1/2}
\end{equation}
where $7.95 \times 10^5\,{\rm s} \approx 9.2$ days.
Note that the SNR of the template also scales like $t_{\rm coh}$.

Given the situation illustrated by Fig.~\ref{fig:delay-motivation}a, where $f_0(t)$ and $f_1(t)$ cross at some point, let $f_{1,\tau}(t)$ (the orange curves) be a copy of $f_1(t)$, but shifted in time by amount $\tau$ (which can be either positive or negative).  Then there is a range of $\tau$ such that the f-t tracks of $f_0(t)$
and $f_{1,\tau}(t)$ {\it also} cross.    For small $\tau$, the moment at which the two curves cross is shifted from the original crossing time by $\Delta t_c =  (\dot f_1/\Delta\dot f)\,\tau \simeq \tau/\lambda$.
This is illustrated in Fig.~\ref{fig:delay-motivation}b, for both a positive and a negative value of $\tau$.
And $\Delta \dot f$ at the new crossing time will typically be close to its value at the original crossing point (we'll also explain why below)  so $|\langle h_0|h_1\rangle| \approx |\langle h_0|h_{1,\tau}\rangle|$.
Letting $|d\rangle$ represent the LISA data,
we next note that, by using the standard ``FFT trick'',
calculating the inner product $\langle d|h_{1, \tau}\rangle$ for all $\tau $ is only a  factor $\sim 20-50 $ times more expensive than calculating the single inner product.
Here ``for all $\tau$'' means at every trial delay $\tau_j$.
For each template, we look for excess power across neighboring
delays in the matched-filter output
$\rho_j\equiv\langle s|h_{\tau_j}\rangle$.
We define the score $H_{i,N}$ for a window of width $N$ starting
at delay index $i$, and the search statistic $H$, by

\begin{equation}\label{defH}
\begin{aligned}
H_{i,N}
&\equiv
\frac{\displaystyle\sum_{j=i}^{i+N-1}
      \bigl(|\rho_j|^2-2\bigr)}
     {\sqrt{4N/Q_{\rm id}}}, \\[4pt]
H &\equiv \max_{i,N} H_{i,N}.
\end{aligned}
\end{equation}

$H_{i,N}$ has been defined so that in the presence of noise alone (and for fixed $i$ and $N$), it has mean value $0$ and \edit{rms approximately 1}. At each delay $j$, $|\rho_j|^2-2$ is the matched-filter power in excess of its mean in noise. For each $N$, we slide a top-hat kernel of width $N$ along the delay axis. At position $i$, the kernel sums the excess power with equal weight over delays $i$ through $i+N-1$. We divide this sum by \edit{its approximate noise standard deviation}, $\sqrt{4N/\edit{Q_{\rm id}}}$, which accounts for correlations between delays. The largest normalized sum over all positions $i$ and kernel widths $N$ gives $H$. \edit{We use the same $Q_{\rm id}$ for each width.}

The normalization can also be understood in terms of
$N_{\rm id} \equiv N\,Q_{\rm id}$, the effective number of
independent delays in a window of length $N$. In terms of
$N_{\rm id}$, the window score in Eq.~(\ref{defH}) can be written as
\begin{equation}\label{defHb}
H_{i,N}
= \frac{1}{\sqrt{4N_{\rm id}}}\,
  \frac{N_{\rm id}}{N}
  \sum_{j=i}^{i+N-1}\bigl(|\rho_j|^2-2\bigr).
\end{equation}
The factor $N_{\rm id}/N$ rescales the sum to account for correlations,
and $\sqrt{4N_{\rm id}}$ is the noise standard deviation for a sum of
$N_{\rm id}$ independent terms.

\begin{figure*}[t]
\centering
\includegraphics[width=\textwidth]{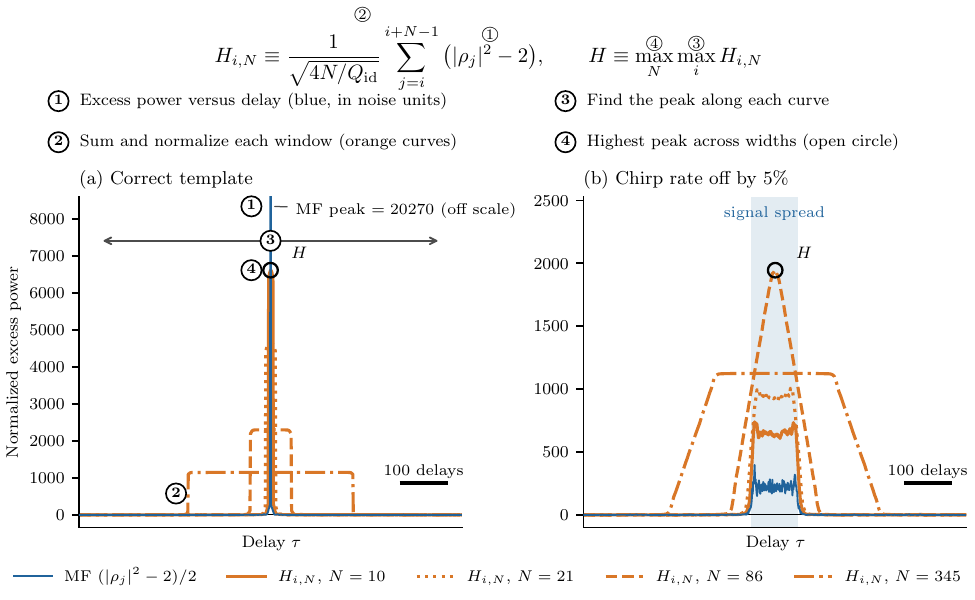}
\caption{Matched-filter and windowed responses for the same linear chirp
in white noise at $\mathrm{SNR}=200$. Blue (1) shows the excess
matched-filter power at each delay in units of its noise standard
deviation. Each orange curve (2) shows the normalized sum for one
window length as its center moves along the delay axis (3). The open
circle (4) marks $H$, the highest orange peak.
(a) With the correct chirp rate, the blue peak extends off scale.
(b) A $5\%$ chirp-rate mismatch spreads the signal power over about
100 delays (shaded band). The $N=86$ window gives the largest response,
about five times the blue peak.}
\label{fig:h-diagram}
\end{figure*}

Figure~\ref{fig:h-diagram} shows how windowing changes the response in
delay. With the correct chirp rate, the matched filter gives the highest
peak, but the windowed response is broader: even a window centered away
from the signal delay can include the peak. With a mismatched chirp
rate, the matched-filter power is already spread across delays. A range
of window centers can collect much of that power, giving a broad
response whose peak now exceeds the single-delay peak.

Much of this paper will be concerned with calculating (or estimating) $H$ for various cases, and comparing to the sensitivity of the phase-optimized matched-filter statistic $\mathrm{P}$ defined by
\begin{equation}
\mathrm{P} \equiv \max_{i} P_i
\end{equation}
where
\begin{equation}
\mathrm{P_i} \equiv \big(|\rho_i|-\sqrt{\pi/2}\big)/\sqrt{2-\pi/2}
\end{equation}

The factors in the definition of $P_i$ have been chosen so that, for noise alone, the mean of $P_i = 0$ and its standard deviation equals one.
\subsection{Calculating $H$ efficiently}\label{sec:efficient}
We defined $H$ above.  Here we describe our method for calculating $H$  efficiently.
Clearly, calculating $H$ (for a given template $h$) entails doing many sums of the form
$\edit{\sum_{j=i}^{i+N-1}} \big(|\rho_j|^2 -2\big)$. Given the entire vector $\big(\edit{|\rho_0|^2 -2, |\rho_1|^2 -2, |\rho_2|^2 -2} ,\cdots \big)$ --one entry for each trial sample-- we calculate the cumsum of this vector once and store it;  then for any pair $(i, i+N)$,
$\edit{\sum_{j=i}^{i+N-1}} \big(|\rho_j|^2 -2)$ is given simply by $\big({\rm cumsum}[i+N] -{\rm cumsum}[i]\,\big)$.
\edit{Here $\mathrm{cumsum}[0]=0$ and $\mathrm{cumsum}[m]=\sum_{j=0}^{m-1}(|\rho_j|^2-2)$, with periodic extension at the end of the delay grid.}

We approximate the maximization over all N  by replacing it with a maximization over a small number of $N$ values. That is, we replace
$\max_N$  (the maximization over all $N$) with  $\max_{(N_0, N_1, N_2,...,N_f)}$ (the maximization over these values of $N$).
In practice, we have found the search works well even if the number of $N_i$ is $\sim 4$; in practice, we take the $N_{i+1} $ to be either $2$ or $4$  times $N_i$.
The maximization over $i$ is done with the numpy {\it max} and {\it argmax} functions.

Since, to reduce the computational cost, our approximate version replaces the maximization over all $N$ with the maximization over a few possible values of $N$, it may be surprising that the approximate version is, nevertheless, a continuous function on parameter space.  To see this, it is helpful to first fix an $i$ value and perform just the maximization over the $\sim 4$ choices
$N_0, N_1, N_2, N_3$, and consider that ``fixed-$i$'' function.  Parameter space then is divided into regions depending on which of the $N_k$ maximizes the function. E.g., consider some region where $N_1$ maximizes
the function, adjacent to a region where $N_2$ gives the maximum, with the two regions separated by a boundary.  At the boundary, $N_1$ and $N_2$ must give the same value.  So the function is continuous at the boundary, and smooth away from the boundary.  The same argument can be made about the maximization over $i$, so our approximate version of $H$ is continuous everywhere on parameter space, despite the discrete jumps in the values $(i,i+N-1)$ that do the maximizing.  We expect that to be a useful property, since many optimizers are designed to optimize a continuous function.

\subsection{Comment on other applications of our basic picture}\label{sec:otherapps}

We note here that the pictures that motivated our statistic $H$ suggest other detection statistics.  For instance for each template one could calculate a version $S$ of the semi-coherent statistic. (Calculating S basically involves dividing the template $h$ into segments (either in time- or frequency-space) $i$, for $i$ from 1 to some value $N_{\rm seg}$, calculating the matched-filter power $|\rho_i|^2$ for each segment, and then summing over segments.  (The user ``chooses'' the value of $N_{\rm seg}$ and how to divide up the original template, which is why we referred to different ``versions''.)  A common choice is for the segments to have equal time duration.)  It should be clear that one template and nearby time-slides of that template will have comparable values of $S$.
Using the ``FFT trick'' again, it should be relatively cheap to calculate $S$ for all time-slides, and then look for a region of excess power.
We intend to explore this and other variations on $H$ in future work.

\section{Back-of-the-envelope estimate of the \edit{mean responses} of $H$ and  P}\label{sec:back}
In this section we will estimate the \edit{mean responses} of our H statistic and P.
First we discuss the \edit{mean responses} of $P_i$ and $H_{i,N}$; i.e., the \edit{mean responses} before the maximizations over $i$ and $(i,N)$, respectively.
Recall we defined $P_i$ and $H_{i,N}$  so that, in the presence of noise alone, \edit{both have mean zero, with unit standard deviation for $P_i$ and approximately unit standard deviation for $H_{i,N}$}.
\edit{For either fixed score $A$, define the signal contribution by
$A^h  \equiv \langle A(h+n)\rangle_n-\langle A(n)\rangle_n$.
Here we estimate these mean shifts before maximizing over delays and window widths.}

\edit{Let $\nu_j$ be the magnitude of the signal-only overlap at trial delay $j$.
The mean excess power in cell $j$ is $\nu_j^2$. In our estimates, we take
$\nu_j\simeq\bar\rho$ over the $N$ delays in the chosen window.}
Then
\begin{equation}\label{eq:snrH}
 H^h  \approx \frac{1}{2}\, \bar \rho^{\,2} \, N_{\rm id}^{1/2}
\end{equation}

\edit{At a fixed delay, the magnitude follows a Rice distribution in signal plus noise. Expanding its mean (over random noise draws) for small $\bar\rho$ gives}
\begin{equation}\label{ratio}
P^h = \frac{\sqrt{\pi/2}}{4\sqrt{2-\pi/2}}\,\bar\rho^2+O(\bar\rho^4).
\end{equation}
\edit{In Eq.~\eqref{eq:snrH}, $N_{\rm id}$}
is the number of statistically independent time-slides that have comparable overlap with the embedded signal.   If we approximate $|\tilde h(f)|^2/S_n(f)$ as white inside some frequency interval $[f_{\min}, f_{\max}]$, then we show in Appendix B that
$N_{\rm id} \approx N (\delta \tau \, \Delta f)$
where  $\delta \tau$ is the  the spacing between consecutive trial delays, $\Delta f \equiv (f_{\max} - f_{\min}) $, and $N$ is the number of time-slides of the template that give substantial overlap with the embedded signal.
For the parameters we used earlier, i.e., the SNR is acquired over 5 mHz band, traversed over 1 year, and $\lambda = 0.1$, we have $N_{\rm id} \approx 1.58\times10^{4}$.  For an in-band matched-filter SNR of $\rho_b=20$, we approximate $\rho_{mf} \approx \rho_b (t_{coh}/yr)$, and using the approximation of Eq.~\eqref{eq:tcoh} (with $\lambda = 0.1$) we find $\rho_{mf} \approx0.16$, \edit{giving $P^h\simeq0.0122$ 
and $H^h\simeq1.61$ for this analytic window, or a factor $\simeq 132$ greater.
This factor is $\simeq \sqrt{N_{id}} $ , as expected, and illustrates how $H$ can accumulate signal power even when the overlap at each delay is weak. Note that $H^h/P^h$ scales as $\lambda^{1/2}$, so that even at $\lambda = 10^{-3}$, we would estimate $H^h/P^h \approx 13$.

Both searches subsequently maximize over many correlated trials. We assess their performance using the
noise-only thresholds in Table~\ref{tab:thresholds} and the injection recoveries in Table~\ref{tab:recovery}.}

\section{A Chebyshev model for EMRI waveforms}\label{sec:model}
EMRI waveforms are notoriously expensive to generate, owing both to their multiple harmonics and their slow evolution.
To isolate the effect of the search statistic from waveform-generation cost, we use a five-parameter model of a single harmonic, with unit Fourier amplitude in $[f_{\min},f_{\max}]=[3,8]\,$mHz and zero amplitude outside this band.
Both injections and search templates belong to this reduced family.

The five parameters $\bm\alpha=(\alpha_0,\ldots,\alpha_4)$ describe the logarithm of the inverse chirp rate:
\begin{equation}\label{eq:cheb-model}
 \ln\Lambda(y)=\sum_{i=0}^4\alpha_i U_i(y),\qquad
 \Lambda(y)\equiv f_{\rm mid}^2\frac{dt}{df}.
\end{equation}
Here $U_i$ are Chebyshev polynomials of the second kind, $f_{\rm mid}=\sqrt{f_{\min}f_{\max}}$, and the log-frequency coordinate $y \equiv 2\, \frac{ln(f/f_{mid})}{ln(f_{max}/f_{min})}$ is defined so that $[f_{min}, f_{max}]$ gets mapped to  $[-1,1]$ (which is standard domain for Chebyshev polynomials).
The Fourier phase $\Psi(f)$ is obtained by integrating $d^2\Psi/df^2=2\pi\,dt/df$ twice; the integration constants specify an  overall phase and the instant when the frequency sweeps through $f_{mid}$;  both are maximized over in the search.
Appendix~\ref{Cheby} gives the coordinate mapping and further details on the numerical construction.

We set the parameter scales using a catalog of single-harmonic fits generated with \texttt{FastEMRIWaveforms}~\cite{Katz:2021yft}.
We fit each catalog source directly with the five coefficients in Eq.~\eqref{eq:cheb-model}.
These fits define the search boxes and synthetic signals.
About $40\%$ of the sampled sources pass the selection cuts: their harmonic crosses the full band within one year, and the five-coefficient model fits their phase well (Appendix~\ref{Cheby}.1).
The catalog gives physically motivated coefficient scales, but its fit criterion differs from the search overlap and does not establish waveform accuracy for physical EMRIs.
The experiment tests optimization within the reduced family; waveform-model error and detector modulation are excluded.

We conclude this section by deriving a helpful estimate.
Using Eq.~(\ref{eq:cheb-model}) and $U_0(y) = 1$, we can write
\begin{equation}
\dot f = f_{\rm mid}^2 \, e^{-\alpha_0} \, e^{-\sum_{i=1}^4\alpha_i U_i(y)}
\end{equation}
From the ranges of the coefficients in the second column of Table~\ref{tab:alpha-bounds}, we see that the coefficients $\alpha_i$ decrease rapidly with increasing $i$; i.e., the Chebyshev expansion converges rapidly. When comparing two waveforms, as long as $\Delta \alpha_0$ dominates over the other $\Delta \alpha_i$ (for $i \ge 1$), then $\Delta \dot f \approx - \dot f \Delta \alpha_0$, which implies that
$\lambda$ ( $\equiv \Delta \dot f/ \dot f$) $\approx -\Delta \alpha_0$, which justifies our approximation of $\lambda$ as constant over the f-t trajectory. It also implies that $\lambda \approx -\Delta \Psi(f)/\Psi(f)$; e.g., if $\lambda = 0.01$, then the $\Psi(f)$ of the template and embedded signal differ by $\sim 1\%$.

\section{Search experiments}\label{sec:search}

We compare
search results using $H$ with results using the coherent matched-filter statistic P.
In both cases we use the differential evolution optimizer, with the options for population size and the allowed number of generations also set to the same values.

\subsection{Data and search settings}

The search data are always of the form $d=h_0+n$, where $h_0$ is one model signal and $n$ is an instantiation of stationary white Gaussian noise.
We use a one-year observation, a $20\,$s data sampling interval, and evaluate at trial delays of spacing $\edit{\delta \tau \simeq200}$\,s in the $3$--$8\,$mHz band of Sec.~\ref{sec:model}.
\edit{We define the in-band injection SNR $\rho_b$ as the noiseless matched-filter amplitude at the true template and exact injection delay, using the unit-quadrature convention of Sec.~\ref{sec:motivations}. We report the injection SNRs to one decimal place.}
Arrival time and phase are maximized over for each template, leaving five coefficients to optimize.
Both objective functions use the same data, templates, and delay grid. \edit{All recovery injections have delay $0.1T_{\rm obs}$ and the same flat in-band Fourier amplitude. At the true template, the nearest grid cell retains 75.7\% of the exact-delay noiseless amplitude ($10.7$ for $\rho_b=14.1$).}
For $H$, the window ladder $\mathcal W=\{10,21,86,345\}$ spans approximately $33\,$minutes to $0.8\,$days.
Appendix~\ref{Cheby}.2 gives the delay grid and normalization conventions.

We search two rectangular coefficient boxes.
The catalog box spans the accepted coefficients, with a margin of $20\%$ of each coefficient's range added at each boundary.
The second box is ten times wider about the same center in every coordinate, increasing the volume by $10^5$.
This comparison tests how performance changes when the search must explore a larger region.
We select 16 sources from the catalog and inject each at five SNRs, $\rho_b=14.1, 17.0, 21.2, 24.0,$ and $28.3$.
Each source uses the same underlying noise draw across SNRs, statistics, and boxes; three optimizer seeds are also paired across these comparisons.

\begin{table}[t]
\caption{Lower and upper bounds on the five Chebyshev coefficients in the
catalog and widened search boxes. Values are rounded to three significant figures.}
\label{tab:alpha-bounds}
\begin{ruledtabular}
\begin{tabular}{lrr}
Coefficient & Catalog box & $10\times$ box \\
\hline
$\alpha_0$ & $[10.1,\ 12.2]$        & $[0.796,\ 21.5]$ \\
$\alpha_1$ & $[-1.05,\ -0.539]$     & $[-3.32,\ 1.74]$ \\
$\alpha_2$ & $[-0.0673,\ 0.00668]$  & $[-0.400,\ 0.339]$ \\
$\alpha_3$ & $[-0.00708,\ 0.00334]$ & $[-0.0540,\ 0.0502]$ \\
$\alpha_4$ & $[-0.00149,\ 0.000605]$ & $[-0.0109,\ 0.0100]$ \\
\end{tabular}
\end{ruledtabular}
\end{table}

\subsection{Optimizer and budget}

Both objective functions use differential evolution~\cite{storn1997differential,scipy} with a population of 200 candidate coefficient vectors.
The optimizer generates trial candidates by perturbing the best current vector using differences between population members, then mixing the proposed coefficients with those of the candidate being updated.
A trial replaces that candidate only if it improves the value of the objective function.
The implementation settings are given in Appendix~\ref{Cheby}.4.

We report every search at $10{,}000$ generations.
For each statistic, box, and SNR, the 48 runs are three optimizer restarts on each of 16 source/noise realizations.
The restarts measure optimization variability on shared data; they are not independent noise realizations.
We call the highest-scoring member of the current population its \emph{leader}.
Each objective requires one inverse FFT per template; $H$ additionally requires cumulative sums and window maxima.
The comparison fixes the population and generation budget rather than asserting identical wall-clock cost.

\subsection{Localization criterion}

We measure the distance between the leading candidate $\hat{\bm\alpha}$ and the injected coefficients $\bm\alpha_{\rm in}$ using
\begin{equation}\label{eq:search-distance}
 \ell^2=(\hat{\bm\alpha}-\bm\alpha_{\rm in})^T
 g(\bm\alpha_{\rm in})(\hat{\bm\alpha}-\bm\alpha_{\rm in}),
\end{equation}
where $g$ is the phase-derivative metric defined in Appendix~\ref{Cheby}.5.
A run is localized at a given generation if its leader has $\ell<10$.
This criterion allows for displacement of the $H$ maximum from the injected parameters.
The chosen radius is an operational recovery criterion, not a parameter-estimation confidence region.

\subsection{Significance calibration}

Localization and significance answer different questions.
Localization can be measured here because the injected parameters are known.
Significance is calibrated with 240 searches of noise-only data per box, each using the same statistic, box, optimizer settings, and $10{,}000$-generation budget as the signal runs.
For each statistic and box, the threshold is the empirical 99th percentile of the final leader values, giving a nominal $1\%$ false-alarm rate per complete search.
With 240 noise realizations, this tail is sampled by only a few searches.
For each statistic and box, we resample the 240 final
noise-only leader values with replacement 2,000 times, computing the
99th percentile each time. Table~\ref{tab:thresholds} gives the 16th
and 84th percentiles of these estimates as the bootstrap interval bounds.
We classify each run as localized, significant but unlocalized, or missed.
Here \emph{missed} means that the final leader is below its search threshold.
Every localized leader also exceeds its threshold.
The best-of-three curves summarize the benefit of restarts; a best-of-three search would need its own calibration and is not assigned a false-alarm rate.

\begin{table}[t]
\caption{Empirical 99th-percentile thresholds from 240 noise-only searches per statistic and box. Brackets give 68\% bootstrap intervals.
}
\label{tab:thresholds}
\begin{ruledtabular}
\begin{tabular}{lll}
box & statistic & threshold [interval] \\
\hline
catalog & $H$ & $17.9\ [17.4,19.0]$ \\
catalog & P& $10.47\ [10.37,10.54]$ \\
$10\times$ & $H$ & $19.4\ [18.8,20.3]$ \\
$10\times$ & P& $11.22\ [11.01,12.22]$ \\
\end{tabular}
\end{ruledtabular}
\end{table}

\section{Results}\label{sec:results}

\subsection{Response away from the signal}

\begin{figure*}[t]
  \centering
  \includegraphics[width=\textwidth]{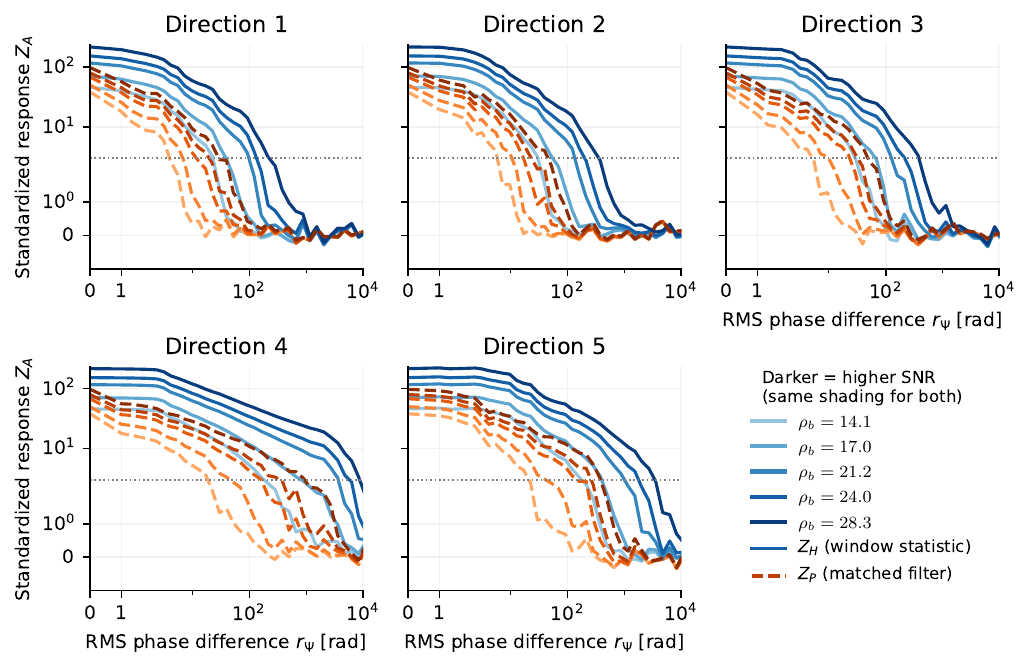}
  \caption{Response to template mismatch along five phase-metric directions, one per
panel. Solid blue curves show $Z_H$ and dashed orange curves show $Z_P$
versus the rms phase difference $r_\Psi$. Each response is measured in
units of its own noise standard deviation. Darker curves indicate higher
injected SNRs ($\rho_b=14.1, 17.0, 21.2, 24.0, 28.3$). Averages use 48 realizations
with signal and 1000 with noise alone. \edit{For this figure, the delay spacing is approximately $200\,\mathrm{s}$ for $H$ and $100\,\mathrm{s}$ for $P$. The dotted line} marks $Z_A=3$. Both axes are linear below 2 and logarithmic above.}
  \label{fig:decay}
\end{figure*}

A broader response can help a search only if displaced templates retain a measurable signal contribution.
Figure~\ref{fig:decay} examines this first step along five directions through one fiducial source, at five injection SNRs from $14.1$ to $28.3$.

For either objective $A\in\{H,P\}$, we plot
\begin{equation}\label{eq:landscape-excess}
 Z_A(\bm\alpha)=\frac{\langle A(h_0+n;\bm\alpha)\rangle_n-\mu_{A,0}}{\sigma_{A,0}}.
\end{equation}
Here $\mu_{A,0}$ and $\sigma_{A,0}$ describe the fixed-template noise background; the averaging procedure is specified in the figure caption and Appendix~\ref{Cheby}.5.
The horizontal coordinate is the rms phase difference after removing a constant phase, as defined in Appendix~\ref{Cheby}.5.
The level $Z_A=3$ is a comparison reference, not a detection threshold, and (of course) there is no guarantee that these five directions capture the behavior of $\Delta \Psi$ on the full five-dimensional space.
Note that at the true template, H rises farther above its own noise mean than P does above its own noise mean, in units of each statistic’s noise standard deviation. That is what the higher blue peak means; it does not tell us which statistic detects more signals at a fixed false-alarm rate. \edit{$H$ sums excess power over a window, whereas $P$ measures peak matched-filter amplitude.}

\subsection{Recovery within a fixed budget}

\begin{figure*}[t]
  \centering
  \includegraphics[width=\textwidth]{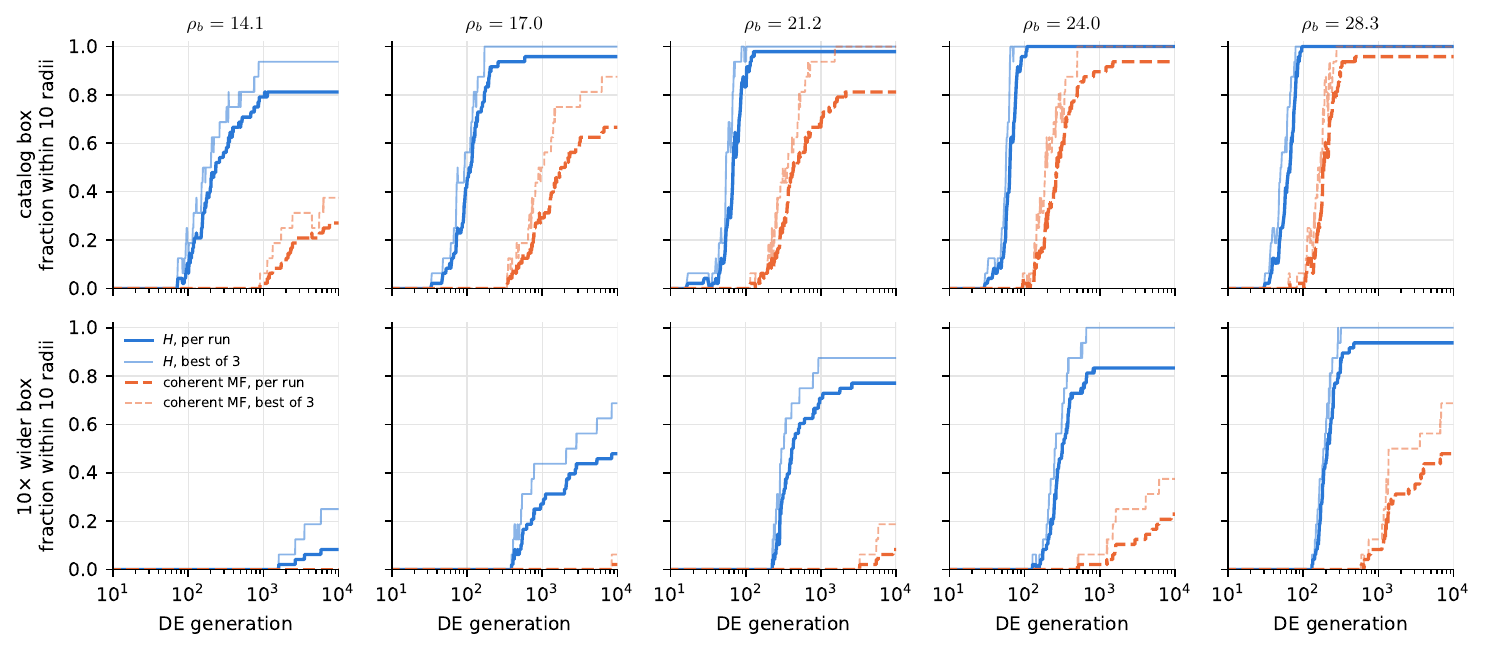}
  \caption{Localization as a function of search budget for $H$ (solid) and
  the coherent matched filter (dashed). Thick curves give the fraction of
  48 runs whose current leader satisfies $\ell<10$; thin curves give the
  fraction of 16 sources with at least one localized leader among three
  optimizer seeds. The top row uses the catalog box and the bottom row the
  box ten times wider in each coordinate. Statistics and boxes share the
  sources, noise draws, and optimizer seeds. All curves end at the reported
  budget of $10{,}000$ generations.}
  \label{fig:recovery}
\end{figure*}

Figure~\ref{fig:recovery} tests whether maximizing $H$ improves localization under the common search settings.
It shows the fraction of current leaders within $\ell<10$ as the run proceeds, rather than the fraction that has ever entered this region.
The thick curves count individual runs; the thin curves count sources localized by at least one of three restarts.
Table~\ref{tab:recovery} gives the outcomes at the common budget.

In the catalog box, $H$ localizes at least 46 of 48 runs at $\rho_b\ge17.0$, already by generation 1000.
The matched filter needs more generations: at $\rho_b=17.0$, it localizes 14 runs by generation 1000 and 32 by generation $10{,}000$.
At $\rho_b=14.1$, the final counts are 39 for $H$ and 13 for the matched filter.
The gap narrows at higher SNR, where both methods localize most runs.

The wider box makes the search harder for both methods.
At $\rho_b=17.0$, $H$ localizes 23 of 48 runs, compared with one for the matched filter.
At $\rho_b=28.3$, the counts are 45 and 23.
The difference is already clear at generation 1000: at $\rho_b=21.2$ and $24.0$, $H$ localizes 34 and 40 runs, while the matched filter localizes zero and one.
Both methods struggle at $\rho_b=14.1$, with four localized runs for $H$ and none for the matched filter.
Table~\ref{tab:recovery} gives the recovery percentages. \edit{In the catalog box, $H$ at $\rho_b=14.1$ and $P$ at $\rho_b=21.2$ each localize 39 of 48 runs. In the wider box, $H$ at $\rho_b=17.0$ and $P$ at $\rho_b=28.3$ each localize 23 of 48 runs. At fixed source parameters, distance scales inversely with SNR. Using the unrounded injection SNRs, we obtain distance ratios of $1.5$ in the catalog box and approximately $1.67$ in the wider box at these localization fractions.}

\begin{table*}[t]
\caption{Localization at $10{,}000$ generations with the criterion $\ell<10$, in percent.
Entries give the percentage of individual runs localized (48 runs: 16 sources
$\times$ 3 optimizer seeds), followed in parentheses by the percentage of sources
localized by at least one of the three seeds (16 sources).
Percentages are rounded to the nearest integer.}
\label{tab:recovery}
\begin{ruledtabular}
\begin{tabular}{llccccc}
box & statistic & \multicolumn{5}{c}{Injection SNR $\rho_b$} \\
\cline{3-7}
 &  & $14.1$ & $17.0$ & $21.2$ & $24.0$ & $28.3$ \\
\hline
catalog & $H$ & 81 (94) & 96 (100) & 98 (100) & 100 (100) & 100 (100) \\
catalog & P& 27 (38) & 67 (88) & 81 (100) & 94 (100) & 96 (100) \\
$10\times$ & $H$ & 8 (25) & 48 (69) & 77 (88) & 83 (100) & 94 (100) \\
$10\times$ & P& 0 (0) & 2 (6) & 8 (19) & 23 (38) & 48 (69) \\
\end{tabular}
\end{ruledtabular}
\end{table*}

\subsection{Significance of the final leaders}

Table~\ref{tab:outcomes} separates localization from significance.
$H$ produces more above-threshold leaders at every box and SNR except the catalog box at $\rho_b\ge21.2$, where both statistics produce above-threshold leaders in all 48 runs.
In the wider search box at $\rho_b\ge24.0$, $H$ misses at most four runs, while the matched filter misses at least 14.
Moving the thresholds across their 68\% bootstrap intervals changes one classification in each of four cells; all other counts remain unchanged.

\begin{table*}[t]
\caption{Outcomes at $10{,}000$ generations, in runs out of 48. Localized:
$\ell<10$. Significant, unlocalized: above the empirical 99th-percentile noise threshold
but $\ell\ge10$. Missed: below threshold.
Every localized leader is above threshold.}
\label{tab:outcomes}
\begin{ruledtabular}
\begin{tabular}{lllccccc}
box & statistic & outcome & \multicolumn{5}{c}{Injection SNR $\rho_b$} \\
\cline{4-8}
 &  &  & $14.1$ & $17.0$ & $21.2$ & $24.0$ & $28.3$ \\
\hline
catalog & $H$ & localized & 39 & 46 & 47 & 48 & 48 \\
 & & significant, unlocalized & 7 & 2 & 1 & 0 & 0 \\
 & & missed & 2 & 0 & 0 & 0 & 0 \\
catalog & P& localized & 13 & 32 & 39 & 45 & 46 \\
 & & significant, unlocalized & 12 & 9 & 9 & 3 & 2 \\
 & & missed & 23 & 7 & 0 & 0 & 0 \\
$10\times$ & $H$ & localized & 4 & 23 & 37 & 40 & 45 \\
 & & significant, unlocalized & 3 & 7 & 4 & 4 & 1 \\
 & & missed & 41 & 18 & 7 & 4 & 2 \\
$10\times$ & P & localized & 0 & 1 & 4 & 11 & 23 \\
 & & significant, unlocalized & 1 & 0 & 4 & 3 & 11 \\
 & & missed & 47 & 47 & 40 & 34 & 14 \\
\end{tabular}
\end{ruledtabular}
\end{table*}

\subsection{Partial matches}\label{sec:partial}

\begin{figure}[t]
  \centering
  \includegraphics[width=\columnwidth]{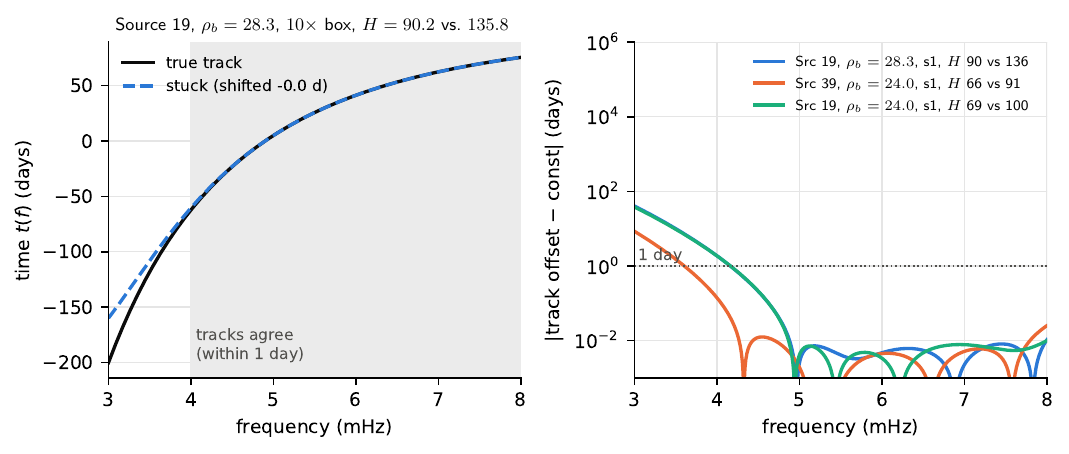}
  \caption{Track structure of selected localization failures at generation
  $10{,}000$ in the wider box. Left: injected track (solid) and a failed search's template (dashed), aligned by a constant time shift of less than $0.01\,$d. The shaded frequency interval marks agreement within one day.
  Right: absolute residual track offsets after this alignment for three
  runs from two sources. The legend compares each failed leader's $H$ with
  the value from a localized catalog-box run on the same data.
  The one-day band is a visualization criterion, not the localization cut.}
  \label{fig:partial}
\end{figure}

Recovery fractions alone do not explain why a run fails.
Figure~\ref{fig:partial} shows three $H$ runs from two sources that exceed threshold but fail to localize in the wider box.
Each source is localized in the catalog box.
Among these wider-box failures, we selected examples at the highest SNR with the broadest track agreement.
The figure compares the injected time--frequency track with the final leader's track at generation $10{,}000$.
We align the tracks by a constant time shift and identify intervals agreeing within one day (Appendix~\ref{Cheby}.6).
This track diagnostic is separate from the coefficient-space localization criterion.

The matching intervals begin between $3.4$ and $4.0\,$mHz and extend to $8\,$mHz.
At lower frequencies, the templates depart substantially from the signal.
Their $H$ values reach $66$--$73\%$ of those from localized catalog-box searches on the same data, even though the templates lie 280--1900 metric radii from the injected parameters.
They illustrate a limitation of the objective: a partial track agreement can support a substantial score without recovering the full signal.
We also checked all 83 significant but unlocalized leaders in Table~\ref{tab:outcomes}.
Using the offset scan in Appendix~\ref{Cheby}.5, we found that 81 of these 83 leaders agree with the injected track to within one day over a continuous interval spanning at least $20\%$ of the frequency band.
The median matching fraction is $87\%$, compared with $4\%$ for missed runs.
The two exceptions, both matched-filter leaders at $\rho_b=14.1$, agree over less than $7\%$ of the band and barely exceed the noise threshold.
Thus most significant localization failures retain partial track agreement, although significance alone does not establish a partial match.

\section{Summary and outlook}\label{sec:summary}
The statistic $H$ combines correlation power over neighboring delays to retain contributions from different portions of a mismatched chirp.
In this five-parameter, single-harmonic experiment, $H$ localizes more runs than coherent matched filtering in every tested configuration, using the same population size and number of generations.
The gain is modest in the catalog box at high SNR, where the matched filter also localizes most signals, and grows when the search box is widened.
In the wider box at $\rho_b=17.0$, $H$ localizes 23 of 48 runs, compared with one for coherent matched filtering; at $\rho_b=28.3$ the counts are 45 and 23.
Both objective functions struggle in the wider box at $\rho_b=14.1$.

Significance and localization remain distinct.
$H$ produces more above-threshold candidates, except where both methods already exceed threshold in every run.
Some of these candidates agree with only part of the injected frequency track.

These candidates motivate a subsequent refinement stage that tests full-track agreement and estimates physical parameters.
The present results establish an optimization advantage within the reduced model; they do not determine the sensitivity or cost of a full LISA search.

One possible extension is to use $H$ to search coarse regions of parameter space and pass promising candidates to coherent follow-up.
Designing such a search requires measuring capture probabilities across the full parameter space and calibrating false alarms and missed detections for the complete procedure.

Further tests should include
colored noise, detector motion and response, both polarizations, and multiple harmonics.
We expect that an $H$-based search should be fairly robust to
waveform-model error, but of course that also must be tested.

\section*{Acknowledgements}
We thank Aaron Johnson for intuition-confirming plots, near the start of this work, on the slow fall-off of the match-filter output with distance from the true parameter values.  We also thank Alexander Nitz and Pratyusava Baral for helpful discussions. CC's research was carried out at the Jet Propulsion Laboratory, California Institute of Technology, under a contract with the National Aeronautics and Space Administration (80NM0018D0004). MJBR's research was carried out at Marshall Space Flight Center and supported by the NASA LISA Project Office.
Anthropic’s Claude agentic AI has been used to make the figures, verify calculations, proofread the text for typos
and inconsistencies, produce the software implementation, and suggest wording edits for clarity. The authors have
reviewed all AI output for correctness. \copyright \ 2026.
All rights reserved.

\bibliographystyle{unsrt}
\bibliography{references}

\begin{thebibliography}{1}

\bibitem{gair2004event}
Jonathan~R Gair, Leor Barack, Teviet Creighton, Curt Cutler, Shane~L Larson,
  E~Sterl Phinney, and Michele Vallisneri.
\newblock Event rate estimates for lisa extreme mass ratio capture sources.
\newblock {\em Classical and Quantum Gravity}, 21(20):S1595--S1606, 2004.

\bibitem{speri2026single}
Lorenzo Speri, Rodrigo Tenorio, Christian Chapman-Bird, and Davide Gerosa.
\newblock Single-harmonic search for extreme mass-ratio inspirals.
\newblock {\em Physical Review D}, 113(2):024061, 2026.

\bibitem{cutler2006big}
Curt Cutler and Jan Harms.
\newblock Big bang observer and the neutron-star-binary subtraction problem.
\newblock {\em Physical Review D—Particles, Fields, Gravitation, and
  Cosmology}, 73(4):042001, 2006.

\bibitem{Katz:2021yft}
Michael~L. Katz, Alvin J.~K. Chua, Lorenzo Speri, Niels Warburton, and Scott~A.
  Hughes.
\newblock {Fast extreme-mass-ratio-inspiral waveforms: New tools for millihertz
  gravitational-wave data analysis}.
\newblock {\em Phys. Rev. D}, 104(6):064047, 2021.

\bibitem{storn1997differential}
Rainer Storn and Kenneth Price.
\newblock Differential evolution -- a simple and efficient heuristic for global
  optimization over continuous spaces.
\newblock {\em Journal of Global Optimization}, 11:341--359, 1997.

\bibitem{scipy}
Pauli Virtanen, Ralf Gommers, Travis~E. Oliphant, Matt Haberland, Tyler Reddy,
  David Cournapeau, Evgeni Burovski, Pearu Peterson, Warren Weckesser, Jonathan
  Bright, St{\'e}fan~J. {van der Walt}, Matthew Brett, Joshua Wilson, K.~Jarrod
  Millman, Nikolay Mayorov, Andrew R.~J. Nelson, Eric Jones, Robert Kern, Eric
  Larson, C.~J. Carey, {\.I}lhan Polat, Yu~Feng, Eric~W. Moore, Jake
  VanderPlas, Denis Laxalde, Josef Perktold, Robert Cimrman, Ian Henriksen,
  E.~A. Quintero, Charles~R. Harris, Anne~M. Archibald, Ant{\^o}nio~H. Ribeiro,
  Fabian Pedregosa, Paul {van Mulbregt}, and {SciPy 1.0 Contributors}.
\newblock {SciPy} 1.0: fundamental algorithms for scientific computing in
  {Python}.
\newblock {\em Nature Methods}, 17:261--272, 2020.

\bibitem{cutler1994gravitational}
Curt Cutler and Eanna~E Flanagan.
\newblock Gravitational waves from merging compact binaries: How accurately can
  one extract the binary’s parameters from the inspiral waveform?
\newblock {\em Physical Review D}, 49(6):2658, 1994.

\end{thebibliography}

\appendix
\section{Chebyshev model and numerical conventions}\label{Cheby}

\subsection{Model and phase construction}

For a slowly evolving single harmonic without detector modulation, the stationary-phase relation is $\Psi(f)=2\pi f t(f)-\phi(t(f))$, with $d\phi/dt=2\pi f$~\cite{cutler1994gravitational}.
It follows that $d\Psi/df=2\pi t$ and $d^2\Psi/df^2=2\pi\,dt/df$.
At leading post-Newtonian order, $dt/df\propto f^{-11/3}$, so the logarithm of the inverse chirp rate is linear in log frequency.
This motivates expanding that smooth function rather than the rapidly varying phase.
Here the expansion defines the reduced waveform family used in our numerical experiments.

To map the frequency band onto the Chebyshev interval, define
\begin{equation}\label{eq:cheb-coordinate}
 y=\frac{\ln(f/f_{\rm mid})}{\kappa},\qquad
 f_{\rm mid}=\sqrt{f_{\min}f_{\max}},\qquad
 \kappa=\frac12\ln\frac{f_{\max}}{f_{\min}},
\end{equation}
so that the band maps to $-1\le y\le1$.

The model is defined by Eq.~\eqref{eq:cheb-model}; here we give its phase construction and numerical evaluation.

The second-kind Chebyshev basis obeys $U_0=1$, $U_1=2y$, and $U_{i+1}=2yU_i-U_{i-1}$.
We use five coefficients for both the searches and the catalog fits.

Since $df=\kappa f_{\rm mid}e^{\kappa y}dy$, integration yields
\begin{equation}\label{eq:cheb-phase-integral}
 \Psi(y;\bm\alpha)=2\pi\kappa^2
 \int_0^y e^{\kappa u}
 \left[\int_0^u e^{\kappa v}\Lambda(v;\bm\alpha)\,dv\right]du.
\end{equation}
This convention of integrating from $y =0$ sets $\Psi(f_{\rm mid})=t(f_{\rm mid})=0$. In practice we change $t(f_{mid})$ to some value $t'$ by \edit{multiplying the complex Fourier waveform} by
$e^{-2\pi i f t'}$ and in practice we maximize over $\Psi(f_{mid})$ simply by taking an absolute value.
The implementation evaluates both integrals by cumulative trapezoidal quadrature on 5001 uniformly spaced points in $y$, subtracts the integration constants at $y=0$, and interpolates the phase onto the Fourier grid.

\subsection{Catalog construction}

We draw 2000 systems with central mass $M\in[10^5,10^6]M_\odot$,
secondary mass $\mu\in[10,30]M_\odot$, dimensionless spin
$a\in[0.1,0.9]$, and initial eccentricity $e_0\in[0.1,0.5]$.
The draws are uniform in $\log M$ and uniform in the other three
parameters. For each system, we select the brightest harmonic (always an $l=m=2$, $k=0$ mode; $n=0$ in 80\% of the 2000 draws and $n=1$--$4$ in the rest) under
the LISA noise curve and adjust the initial semi-latus rectum so that
the harmonic enters the band at $f_{\min}$.
We construct the stationary-phase Fourier phase $\Psi_{\rm cat}$ from
the inspiral trajectory and integrated orbital phases.  We fit the
\edit{five Chebyshev coefficients using a phase-agreement score $\mathcal M$ on a grid uniform in log frequency, allowing for a constant phase offset and a phase drift linear in log frequency. The numerical calculation integrates over the}
available track interval and divides by its width. We retain fits
\edit{whose tracks cover} the full band in $y$ and that satisfy
$\mathcal{M}\ge0.99$ and $\alpha_0>0$.

Of the 2000 draws, \edit{1462} yield fits, \edit{1088} cover the full band to the
stated tolerance, and \edit{772} pass all cuts. The reported search campaign
uses 16 injection sources selected at evenly spaced ranks
from a 100-source subsample ordered by central black-hole mass $M$.

\subsection{Implemented objective functions}

\edit{The simulation code uses the input parameter $\rho_{\rm code}$ to set the noise level. In the unit-quadrature convention of Sec.~\ref{sec:motivations}, the optimal in-band SNR is $\rho_b=\sqrt{2}\,\rho_{\rm code}$. We use $\rho_{\rm code}=10, 12, 15, 17, 20$ for each source.}

Both objectives use the matched-filter output of
Eq.~\eqref{eq:delay-correlation}.
\edit{For the threshold and recovery searches} we used a sampling interval $\delta t = 20$s, but considered time delays separated by $\delta \tau = 200$s.   There are at least two simple ways to go from $\delta t = 20$s to $\delta \tau = 200$s.  The first is to just FFT and inverse-FFT the signal in the standard way, yielding $\delta \tau = 20$s, but then use the $Q_{id}$ factor (which would be 0.1) to convert to an "effective" $\delta\tau$ of $200$s.  
What we actually do, to save a factor $\sim 10$ in required computational power, is i)restrict operations to the $3-8$mHz band, effectively moving the band to $0-5$ mHz; ii) multiply by the conjugate template in the \edit{$K=157{,}681$ in-band} Fourier bins, iii) zero-pad
the product to the next efficient FFT length \edit{$L=157{,}696$}, and iv)
take one inverse FFT. This gives $L$ trial delays on a periodic
grid with spacing $T_{\rm obs}/L\simeq 200\,\mathrm{s}$.
The matched-filter objective function $P$ takes the largest $|\rho_j|$ on
this grid.

For $H$ in Eq.~\eqref{defH}, we test every starting delay for
each window width in $\mathcal W$, allowing windows to wrap
from the last delay sample to the first. For the contiguous,
equally weighted Fourier bins used here, we take
$Q_{\rm id}\simeq K/L$. The resulting denominator,
$2\sqrt{NL/K}$, approximates the noise standard deviation of
a fixed window sum over $N$ delay samples. We calibrate both
maximized scores using noise-only searches. Here $L/K=1.0001$, so $Q_{\rm id}\simeq1$ and the denominator is essentially $2\sqrt{N}$.

\subsection{Optimizer settings and localization cut}

We use SciPy's default differential-evolution strategy and
mutation and crossover settings (\texttt{best1bin}, mutation scale
drawn uniformly from $[0.5,1]$ each generation, and crossover
probability $0.7$). We disable SciPy's final local refinement so that localization is
evaluated using the best candidate found by differential evolution
within the stated generation budget.

We count a run as localized if its final leader lies within
10 metric radii of the injection. This cutoff accommodates the
offsets seen in localized $H$ runs, whose leaders lie roughly
1--8 radii from the injection. At the reporting checkpoint, ten
leaders lie between 10 and 30 radii: three for $H$ and seven for
the matched filter. All ten occur in the catalog box at
$\rho_b\leq 21.2$ and agree with the injected track across the full
band. Counting them as localized would not reverse any comparison
in Tables~\ref{tab:recovery} and~\ref{tab:outcomes}.

\subsection{Distances and landscape diagnostics}

For localization, the implemented metric is
\begin{equation}\label{eq:search-metric}
 g_{ij}(\bm\alpha_{\rm in})=\frac12\int_{-1}^{1}
 \frac{\partial\Psi}{\partial\alpha_i}(y;\bm\alpha_{\rm in})
 \frac{\partial\Psi}{\partial\alpha_j}(y;\bm\alpha_{\rm in})\,dy,
 \qquad i,j=0,\ldots,4.
\end{equation}
We evaluate $g$ at the parameters ${\bm\alpha_{\rm in}}$ of the injected signal and hold it fixed in Eq.~\eqref{eq:search-distance}, without projecting out time and phase.
At large distances, $\ell$ is a measure coefficient separation, but is not simply related to coherent mismatch.

\edit{For the five directions in Fig.~\ref{fig:decay}, we subtract the uniform-$y$ mean from each phase derivative before forming the derivative covariance and use its eigenvectors.}
Along each direction, the plotted distance is calculated from the full nonlinear phase difference,
\begin{equation}\label{eq:landscape-rms}
 r_\Psi=\left\langle
 [\Delta\Psi-\langle\Delta\Psi\rangle_f]^2
 \right\rangle_f^{1/2},\qquad
 \Delta\Psi=\Psi(f;\bm\alpha)-\Psi(f;\bm\alpha_{\rm in}),
\end{equation}
where $\langle\cdot\rangle_f$ denotes an average over the uniformly spaced occupied Fourier bins.
This removes
the average of the phase difference, but does not fit out an overall time shift (while H and P {\it do} maximize over delay).

The plotted response is $Z_A$ in Eq.~\eqref{eq:landscape-excess}.
For $H$, subtracting $\mu_{H,0}$ removes the noise mean introduced by maximizing over delays and window lengths; it is distinct from the subtraction of 2 in each correlation-power cell.
This additional centering is used for the response plot, not to redefine the search objective.
Signal and background draws are independent, with paired draws for $H$ and $P$.
The background includes internal maxima, so $Z_A$ is a standardized response, not a Gaussian significance or a full-search false-alarm probability.

\subsection{Track-alignment diagnostic}

This diagnostic tests whether a candidate that fails to localize nevertheless follows part of the injected time--frequency track.
We compute the candidate and injected tracks, $t(f)=(2\pi)^{-1}d\Psi/df$, and their difference $\Delta t(f)$.
A nearly constant difference over a frequency interval means that the tracks follow one another there, up to a time shift.

We scan possible time shifts using every 25th value of $\Delta t(f)$ on the model's log-frequency grid.
This sampling reduces the cost of the scan; each shift is still tested against the full grid.
For each shift, we find continuous intervals where the aligned tracks differ by less than one day.
Across all shifts, we retain the interval containing the most grid points and report its frequency width as a fraction of the full band.
Because the grid is logarithmic, the selected interval is the longest in $\ln f$, while the reported fraction measures its width in $f$.

For the examples in Fig.~\ref{fig:partial}, we refine the displayed alignment using the median track difference over the selected interval.
The diagnostic does not enter the localization or significance criteria.

\section{The factor $Q_{\rm id}$}\label{Qfac}

In Eq.~(\ref{defH}) we defined $Q_{\rm id}$ to be the factor such that $\big(Q_{\rm id}/(4N)\big)^{1/2}\sum_{j =i}^{i+N-1} (|\rho_j|^2 -2) $ \edit{has approximately unit variance with the large-window normalization used in the searches}. In this Appendix we first derive \edit{the exact variance of the window sum and then evaluate its large-window approximation} for a few simple cases.

Let $Y$ be the sum of the squares of N independent random numbers, each drawn from
a Gaussian distribution with rms value =1 . Then, by definition,  $Y$ follows a chi-square distribution with N d.o.f.   However the consecutive numbers in our inverse FFTs generally will not be independent, so here show how to ``account for'' their dependence.
We will begin by allowing their mutual dependence to be quite general, and then specialize to our inverse-FFT case.

   Let $h_i$, i = 1,...N,  be a collection of unit-norm templates, and define
   $Y \equiv \sum_{i=1}^{N}|\langle n|h_i\rangle|^2$, where $n$ is Gaussian noise, and $\langle\cdot|\cdot\rangle$ is the complex inner product defined in Eq.~(\ref{eq:inner-product}).  Then the average value of Y is
\begin{equation}
\bar Y = \sum_{i=1}^{N}\,\overline{\langle n|h_i\rangle\langle h_i|n\rangle} = 2N \, ,
\end{equation}
\noindent
where we have used
$\overline{\langle n|h_i\rangle\langle h_i|n\rangle}  = 2\langle h_i|h_i\rangle = 2$. Similarly its variance $\overline{(Y^2)} - (\overline Y)^2$ is given by

\begin{eqnarray}
\operatorname{Var}(Y) &=& \overline{\big(\sum_{j=1}^N \langle h_j|n\rangle\langle n|h_j\rangle\big)^2 }-4N^2 \label{a}
\\
&=& \sum_{i,j=1}^N \overline{\langle h_i|n\rangle\langle n|h_i\rangle\langle h_j|n\rangle\langle n|h_j\rangle}
- 4N^2 \label{b}
 \\
 &=& \sum_{i,j=1}^N \big(4 + 4\langle h_i|h_j\rangle\langle h_j|h_i\rangle \big) - 4N^2 \label{c}
\\
 &=& 4 \sum_{i,j=1}^N \langle h_i|h_j\rangle\langle h_j|h_i\rangle  \label{d}
\\
&= &4 \sum_{i,j=1; i=j}^N \langle h_i|h_j\rangle\langle h_j|h_i\rangle
+4 \sum_{i,j=1; i \ne j}^N \langle h_i|h_j\rangle\langle h_j|h_i\rangle \label{5e}\\
&=& 4N + 4\sum_{i,j=1; i \ne j}^N \langle h_i|h_j\rangle\langle h_j|h_i\rangle \label{f}
\end{eqnarray}
where the step from Eq.~(\ref{b})
 to Eq.~(\ref{c}) is a special case of Isserlis's theorem.
(We can also demonstrate Eq.~(\ref{5e}) directly, without using Isserlis' theorem, by noting that $\operatorname{Var}(Y)$ must have the form
\begin{equation}
C_1 \sum_{i,j=1; i=j}^N \langle h_i|h_j\rangle\langle h_j|h_i\rangle \, + \,
C_2  \sum_{i,j=1; i \ne j}^N \langle h_i|h_j\rangle\langle h_j|h_i\rangle
\end{equation}
for {\it some} constants $C_1$ and $C_2$, and both $C_1$ and $C_2$ are determined from two special cases: if the $h_i$ are all orthogonal (i.e., $\langle h_i|h_j\rangle = 0$ for $i \ne j$), then the variance would be $4N$; and if the $h_i$ are all identical, the variance is $4\,N^2$.)

The above has all been exact.  We now apply it to three cases:

Case (i):  We take $\frac{|h_0(f)|^2}{S_n(f)}$ equal to some constant in the frequency band $[f_{\min}, f_{\max}]$ and zero outside that band.  Then
$\big|\langle h_0|h_{0,\tau}\rangle\big|^2=
\operatorname{sinc}^2(\pi \Delta f \tau)$. \edit{Let $m$ be a delay index near the center of the window.}
Neglecting ``edge effects'', we approximate the sum in Eq.~(\ref{f}) by
\begin{equation}\label{eq:double_sum}
\sum_{i,j=1}^{N}|\langle h_i|h_j\rangle|^2
\;\approx\;
N\sum_{j=1}^{N}\operatorname{sinc}^{2}\!\bigl(\pi\Delta f\,(m-j)\,\delta \tau\bigr),
\end{equation}
Next, consider the case where the \edit{trial-delay spacing} $\delta \tau$ is $\ll (\Delta f)^{-1}$; then we can approximate the right hand side of (\ref{eq:double_sum}) as
\begin{equation}\label{eq:sum_to_integral}
N \, (\delta \tau)^{-1} \int_{-\infty}^{\infty} \operatorname{sinc}^2 \big(\pi \Delta f\, \tau\big)\, d\tau  \,
\end{equation}
which is simply $N (\Delta f\, \delta \tau)^{-1}$
So in this case,
$Q_{\rm id}\simeq(\Delta f\,\delta \tau)$, and the effective
number of independent samples is $N_{\rm id}=N Q_{\rm id}\simeq N\Delta f\,\delta \tau$.
Note that since $Q_{\rm id}$ scales linearly with $\delta \tau$ and $N$ scales inversely with $\delta \tau$, $N_{\rm id}$ is independent of the sampling rate, as it should be, and also that it equals the number of time samples one would get if sampling at the Nyquist rate appropriate to the frequency range $[f_{\min}, f_{\max}]$. And while we arrived at Eq.~(\ref{eq:sum_to_integral}) by assuming $\delta \tau \ll (\Delta f)^{-1}$ the independence of $N_{\rm id}$ on $\delta \tau$  suggests taking $Q_{\rm id}\simeq(\Delta f\,\delta \tau)$ for {\it all} $\delta \tau$ (at least so long as $\delta \tau < (\Delta f)^{-1}$, i.e., so long as the \edit{delay grid} has not been undersampled, compared to the Nyquist sampling rate.)

We have calculated $Q_{\rm id}$ for two more cases, to help gauge the robustness of this value of $Q_{\rm id}$.
The values below were obtained in basically the same way as above, except the integrals had to be done numerically.
Case(i): $|\tilde h(f)|$ is a constant and $S_n(f)$ equal to some constant $S_0$ between 3 and 8 mHz and $\infty$ outside that range. Then $Q_{\rm id}\simeq\Delta f\,\delta \tau=\delta \tau/(200\,{\rm s})$.

Case(ii): $|\tilde h(f)|^2 \propto f^{-7/3}$ and $S_0(f)$ equal to some constant $S_0$ (between 3 and 8 mHz, same as above). Then $Q_{\rm id}\simeq \delta \tau/( 295\,{\rm s})$.

Case(iii) In this case $S_0(f)$ does not effectively go to $\infty$ at $3$ and $8$ mHz.  As in the previous case,
$|\tilde h(f)|^2 \propto f^{-7/3}$, but here
\begin{equation}
S_n(f)  = \begin{cases}
S_0\ \ \ \ \ \ 3\,{\rm mHz} < f < 8\,{\rm mHz} \\
 \frac{1}{2}  S_0 (1 + (3\,{\rm mHz}/f)^4) \ \ \ \ \ \ f < 3\,{\rm mHz}\\
  \frac{1}{2} S_0 (1 + (f / 8\,{\rm mHz})^2) \ \ \ \ \ \  f > 8\,{\rm mHz}
\end{cases}
\end{equation}
\\

and we find $Q_{\rm id}\simeq\delta \tau/163\,{\rm s}$

\section{Calculating H for a more realistic model of the EMRI amplitude}\label{analytic}
In Sec.~\ref{sec:back} we gave a back-of-the-envelope estimate for \edit{the mean window response of our} ``minimal'' statistic.  Here we \edit{calculate this response} in full detail for a simplified EMRI model; our answer agrees closely with that back-of-the-envelope estimate.

Let $h_0$ be the embedded template, and let $h_T$ be our template.  We use the following simplified model.
For some $f_{\min} \approx 3$ mHz and for some  $f_{\max}$ in the range $\sim 6$--$10$ mHz, we approximate
\begin{equation}
\frac{4 |\tilde h_0(f) \tilde h_T(f)| }{S_n(f)} = \begin{cases}
 \beta\, f^{4/3}_{\min}\, f^{-7/3} \ \ \ \ f_{\min} < f < f_{\max}  \\
 0 \ \ \ \ \ \ \ \ \ \ \ \ \ \ \ \ \ \ {\rm otherwise}
\end{cases}
\end{equation}
(This approximation comes from using the lowest-order PN approximation, and taking $S_n(f) = {\rm const}$ for $f_{\min} < f < f_{\max}$ and $S_n(f) = \infty $ outside that interval.

We also define
\begin{equation}\label{Eq:fdot}
\dot f = \alpha f^{-5/3}_{\min}\,f^{11/3}
\end{equation}
for some dimensionless constant $\alpha$.  The scaling $\dot f = f^{11/3}$ is just the lowest-order PN approximation to $\dot f$.

These actually correspond to quasi-circular EMRI orbits described to lowest PN order, but are accurate enough to show the efficacy of our method.
We find it useful to define $r \equiv (f_{\min}/f_{\max})$
We define $T_{\rm sig}$ to be the duration of the signal in band,  and $\rho_b$ to be the in-band (matched-filter) SNR of the signal. Then
$T_{\rm sig}$  and $\rho_b$ are related to $\alpha$ and $\beta$ by
\begin{equation}
T_{\rm sig} = \frac{3}{8} \alpha^{-1} f^{-1}_{\min} (1 - r^{8/3}) \implies \alpha = \frac{3}{8}\biggl(f_{\min} T_{\rm sig} \biggr)^{-1} (1 - r^{8/3})
\end{equation}
\begin{equation}
\rho_b = \frac{3}{4}\beta (1- r^{4/3}) \implies \beta = \frac{4}{3} \rho_b (1- r^{4/3})^{-1}
\end{equation}
Assuming that $\lambda$ is constant in-band,
it is also easy to show that
\begin{equation}\label{Eq:tcoh}
t_{\rm coh} =\lambda^{-1/2} \alpha^{-1/2} \, f^{5/6}_{\min} \, f^{-11/6}
\end{equation}

Define $|\rho(f)|$ to be the phase-maximized overlap of the embedded signal and a template, when the two t-f trajectories cross at frequency $f_i$.
Then
\begin{equation}
|\rho_i| =  \beta\, f^{4/3}_{\min}\, f_i^{-7/3} \dot f_i \, t_{{\rm coh},i}
\end{equation}
Using the above equations, and recalling that $\dot f \, t_{\rm coh} = \lambda^{-1/2} (\dot f)^{1/2}$, we obtain

\begin{equation}\label{Eq:rhoi}
|\rho_i| =  \beta\, f^{4/3}_{\min}\, f_i^{-7/3} \lambda^{-1/2}(\dot f_i)^{1/2}
\end{equation}

Let the \edit{trial-delay spacing} $\delta \tau = (f_{\max} - f_{\min})^{-1}$. Then we can approximate
\begin{eqnarray}
\sum_{j = i}^{i+N-1} |\rho_j|^2 &\approx&
(\delta \tau)^{-1}
\int |\rho(f)|^2 \lambda (dt/df) df \\
& =& \lambda \, (f_{\max} - f_{\min})\,
\int |\rho(f)|^2 (\dot f)^{-1} df \\
&=& \frac{3}{11}\, (4/3)^2 \rho_b^2 (1-r^{4/3})^{-2} \, (r^{-1} -1)\,  (1 - r^{11/3}) \, .
\end{eqnarray}
\noindent
where the subscript "c" in $t_c$ and $f_c$ refer to locations were two t-f curves cross, and where in the last equation we used $\lambda (\dot f) t^2_{\rm coh} = 1$.
Meanwhile, $N$ (the number of time samples in the inverse FFT that have significant excess) is just
\begin{eqnarray}
N& \approx & \lambda/\delta \tau  \, \int_{f_{\min}}^{f_{\max}}(\dot f)^{-1} df\\
&\approx&  \lambda \,  (f_{\max} - f_{\min})\, T_{\rm sig} \\
&=& \lambda \, (r^{-1} - 1) (f_{\min}\, T_{\rm sig})
\end{eqnarray}
and so
\begin{equation}
(4 N)^{-1/2} = \frac{1}{2}\, (r^{-1} -1)^{-1/2} \lambda^{-1/2} (f_{\min} T_{\rm sig})^{-1/2} \,
\end{equation}

Putting these together
we find that 
\begin{eqnarray}
 H^h &\approx& Q_{\rm id}^{1/2} (4N)^{-1/2}\, \sum_{j = i}^{i+N-1} |\rho_j|^2 \\
&\approx& Q_{\rm id}^{1/2} \, \lambda^{-1/2}\, \frac{3}{22}(\frac{4}{3})^2 \, (r^{-1} - 1)^{1/2} (f_{\min}\, T_{\rm sig})^{-1/2} \rho_b^2 (1 -r^{11/3})\,(1-r^{4/3})^{-2} \\
&=& B \, Q_{\rm id}^{1/2}\,  \lambda^{-1/2} \rho_b^2 \, (f_{\min} T_{\rm sig})^{-1/2}
\end{eqnarray}
where $B$ is the combination
\begin{equation}
B =
\frac{8}{33} \,
(r^{-1} - 1)^{1/2}\, (1 - r^{11/3})(1 - r^{4/3})^{-2}
\end{equation}
Using the same values as in our back-of-envelope estimate: $f_{\min} = 3$ mHz, $f_{\max} = 8$ mHz, $T_{\rm sig} = 1\,$ yr, $\rho_b = 20$, $\lambda = 0.1$, we find $B = 0.572$, while from Appendix~\ref{Qfac} we found that $Q_{\rm id}$ for precisely these assumptions is given by $Q_{\rm id} = (\delta \tau/295\,{\rm s})$, or
$Q_{\rm id}^{1/2} = 0.823$,
and putting this all together, we find $H^h=1.93$, which is $\sim 20$\% higher than \edit{the back-of-the-envelope estimate $H^h =1.61$} in Sec.~\ref{sec:back}. 
Since the signal-only overlap scales as $f^{-1/2}$, its largest value occurs at $f_{\min}$ (actually, a bit above that frequency, when we account for edge effects). Equation~\eqref{Eq:rhoi} gives $\rho_{mf} = 0.221$ at $f_{min}$,  corresponding to a single-delay mean response $P^h_i\simeq0.0234$, which is almost a factor $2$ greater than our back-of-the-envelope estimate in Sec.~\ref{sec:back}. 

Recall that both estimates in  Sec.~\ref{sec:back} took $|\rho_i|$ to be constant across the band, which is a worse approximation for $P^h$ than $H^h$.

\section{Some considerations for implementing a full search}\label{sec:fullsearch}
In Sec.~\ref{sec:summary} we briefly listed some steps that remain in order to implement the H-statistic within a full EMRI search pipeline. Here we outline some initial consideration regarding two of these steps.

\subsection{Effect of Doppler and antenna-pattern modulations}\label{Doppler}

In the bulk of this paper we have neglected the signal modulations due to LISA's orbital motion and time-varying orientation.
Here we briefly examine those effects and estimate at what point they are large enough to significantly impact the analysis. We leave a more complete treatment for later work.

The Doppler effect on the signal is typically a few times larger than the effect of the varying antenna-pattern effect, so we start with the former.
Let $\dot f_{\rm Dop}$ be the Doppler contribution to the $\dot f$ measured by the LISA detector.  Since the Earth's velocity around the Sun is $v/c \sim 10^{-4}$, the maximum value of  $\dot f_{\rm Dop}$
$\sim 10^{-4} \big(\frac{2\pi}{1\,{\rm yr}}\big) f \sim 10^{-13}\, \big(\frac{f}{5\,{\rm mHz}}\big)\,\sin\theta_S $
where $\theta_S$ is the ecliptic colatitude of the source. This modulation produces a roughly sinusoidal wiggle (with period of one year) on top of the intrinsic $f(t)$.   Imagine Fig.~\ref{fig:delay-motivation}, but with that wiggle added to the $f(t)$ curves.  Clearly, as long as $\lambda \dot f$ is at least a factor a few bigger than the $\dot f_{\rm Dop}$, there is almost no change to the basic picture of
time-slides of a given template all intersecting the embedded signal in the $f-t$ plane.
 Clearly, that as long as $\lambda \gtrsim 10^{-3}$,
 our basic algorithm should not be substantially affected.   The time-varying antenna pattern adds another yearly modulation to $\dot f$, with size of order  $(2\pi/(1\,{\rm yr}))^2 \sim 3\times 10^{-14}\,{\rm Hz/s}$.
Comparing these to our  fiducial estimate $\dot f \approx 5\,{\rm mHz}/(1\,{\rm yr}) \sim 1.6 \times 10^{-10}\,{\rm Hz/s}$, we see that for $\lambda > 3 \times 10^{-3}$, we are safe in ignoring these sky-position-dependent modulations.

What do these estimates mean for the search?  As its walkers move through parameter space, the optimizer keeps reducing $\lambda$ as it increases $H$,  and so eventually it reaches points where $\lambda < 3 \times 10^{-3}$.   At that point, one must include the sky location $(\theta_S, \phi_S)$ as search parameters, while something akin to the $\emph F$-statistic might be used to effectively optimize over the spin-direction of the MBH.
How to do these things efficiently is left for future work.

\subsection{Searching for many overlapping sources}
Rate estimates for detectable EMRIs range from $\sim 1/\,$yr to
$\sim 10^4/\,$yr, so the detection algorithm should be able to detect many EMRIs that are observable at the same time. We mention two general strategies for dealing with this.  The first is very simple: first for one EMRI (the first detected will presumably be among the brightest), ``remove it'' from the data, and repeat. The second method we are considering is to put a {\it very} coarse grid on parameter space, with perhaps $10^3 - 10^6$ gridpoints. Then one would search each grid block for some number of generations, and follow up all cases where the final value of $H$ exceeds some threshold.  We intend to explore both of these general strategies with test cases, and then decide which to implement.

\end{document}